\documentclass[aps,prab,reprint,superscriptaddress,amsmath,amssymb]{revtex4-2}
\usepackage{graphicx}
\usepackage{xcolor}
\usepackage[hidelinks]{hyperref}
\newif\ifshowchanges
\ifdefined\ShowChanges\showchangestrue\else\showchangesfalse\fi
\definecolor{revision}{RGB}{185,18,28}
\ifshowchanges
  \DeclareRobustCommand{\rev}[1]{\textcolor{revision}{#1}}
  
\else
  \DeclareRobustCommand{\rev}[1]{#1}
  
\fi
\hypersetup{pdftitle={Polarization recovery and emittance exchange in ultraslow muon beams},pdfauthor={M. Otani}}

\begin{document}
\title{Polarization recovery and emittance exchange in ultraslow muon beams}
\author{M. Otani}
\affiliation{High Energy Accelerator Research Organization (KEK), Tsukuba, Ibaraki, 305-0801, Japan}
\begin{abstract}
This study applies beam manipulation techniques demonstrated with electron beams to achieve both high polarization and low transverse emittance in ultraslow muons produced by laser ionization of muonium. A solenoidal field of 0.175~T applied during muonium formation and ionization increased the retained muon polarization from 50\% to 77.5\%. However, the field introduced angular momentum and transverse coupling, increasing the projected vertical emittance by two orders of magnitude. Skew quadrupoles were used to suppress the transverse coupling and place the larger transverse eigenemittance in the horizontal plane. Two doglegs and a pulsed electrostatic kicker were then used to exchange the horizontal and longitudinal emittances. Particle tracking simulations yielded normalized rms emittances of 0.81 and $0.23~\pi\,\mathrm{mm\,mrad}$ in the horizontal and vertical planes, respectively, comparable to the characteristic transverse emittance of ultraslow muons produced in zero field. After accounting for beam losses and muon decay, the projected gain in the statistical figure of merit for spin-dependent measurements is approximately 2.0.
\end{abstract}
\maketitle

\section{Introduction}
\label{sec:introduction}

Spin-polarized positive muons probe phenomena across a wide range of scales, from local magnetism in materials through muon spin rotation and relaxation ($\mu$SR)~\cite{Blundell1999} to quantum effects through the anomalous magnetic moment of the muon, $a_\mu=(g_\mu-2)/2$~\cite{Aguillard2025}, and could also reveal the chiral structure of new interactions at future lepton colliders~\cite{Hamada2022MuTRISTAN,Sarkar2026Polarization}. In addition to high polarization, low transverse emittance is important for spatially resolved $\mu$SR~\cite{Miyake2013Microscopy} and for reducing beam-related systematic uncertainties in precision measurements of $a_\mu$~\cite{Abe2019MuonG2EDM}. Several approaches to producing low-emittance muon beams have been investigated~\cite{MICE2020Cooling,MICE2024Emittance,Morenzoni1994Moderator,Bao2014Compression,Antognini2020Compression,Taqqu2011Superfluid,Zhang2026Superfluid}. The approach considered here uses laser ionization of thermal muonium ($\mathrm{Mu}=\mu^+e^-$) emitted into vacuum~\cite{Nagamine1995Ultraslow}. At J-PARC, ultraslow muons produced in this way from a silica aerogel target have been accelerated to 100~keV~\cite{Aritome2025Acceleration}. In zero magnetic field, this method retains only half of the initial longitudinal muon polarization~\cite{Ferrell1960}, reducing the statistical sensitivity of measurements that infer the muon spin direction from the angular distribution of decay positrons. A solenoidal field aligned with the initial muon polarization can suppress this loss~\cite{Ferrell1960}. As the muons leave the solenoid, however, they acquire mechanical angular momentum about the beam axis, increasing the projected transverse emittances of the extracted beam~\cite{Piot2006}.

Part of this increase arises from correlations between the horizontal and vertical motion that can be removed by downstream beam optics~\cite{Piot2006,Cornacchia2002Exchange}. For electrons emitted from a photocathode in a solenoidal field, skew quadrupoles have been used to decouple the transverse motion so that the two eigenemittances appear separately in the horizontal and vertical planes~\cite{Piot2006}. A further step is to exchange the larger transverse emittance with a smaller longitudinal emittance. Such an exchange was proposed to obtain low emittance in both transverse planes for x-ray free-electron lasers~\cite{Emma2006Exchange}, and transverse--longitudinal exchange was subsequently demonstrated with an electron beam using two dispersive doglegs and a time-dependent transverse deflector~\cite{Ruan2011Exchange}. For ultraslow muons, the aim is to reduce the transverse emittance while retaining the polarization preserved by the source field. We consider exchange immediately after electrostatic extraction, at kinetic energies ranging from a few keV to 30~keV~\cite{Aritome2025Acceleration,Kanda2023Uline}. At this stage, reducing the transverse emittance could benefit low-energy $\mu$SR directly~\cite{Kanda2023Uline} and facilitate matching to a downstream accelerator~\cite{Abe2019MuonG2EDM,Aritome2025Acceleration}. At such low energies, however, even a modest normalized emittance corresponds to a large geometric emittance. Muons can therefore traverse the exchange optics at large angles and far from the reference orbit, where nonlinear transport may limit the exchange achievable across the full beam distribution.

We address this question through a detailed beamline design study, using beam parameters representative of the J-PARC Materials and Life Science Experimental Facility (MLF) as a benchmark. The design first decouples the transverse motion to place the larger eigenemittance in the horizontal plane, then uses a dispersive section with a time-dependent transverse kicker to couple the horizontal and longitudinal motion. We track a modeled muon distribution through the beamline fields and evaluate the projected emittances and transmission at the exit to determine how much transverse emittance reduction is achievable for the extracted beam.

Section~\ref{sec:concept} describes how the solenoidal field affects polarization retention and the transverse eigenemittances, introduces the statistical figure of merit used to select the target operating field, and presents the beamline concept. Section~\ref{sec:detailed} describes the ultraslow-muon source model, the beamline design, and the resulting beam properties. \rev{Section~\ref{sec:summary} presents our conclusions.}

\section{Conceptual design}
\label{sec:concept}

\begin{figure}[tb]
\centering
\includegraphics[width=\linewidth]{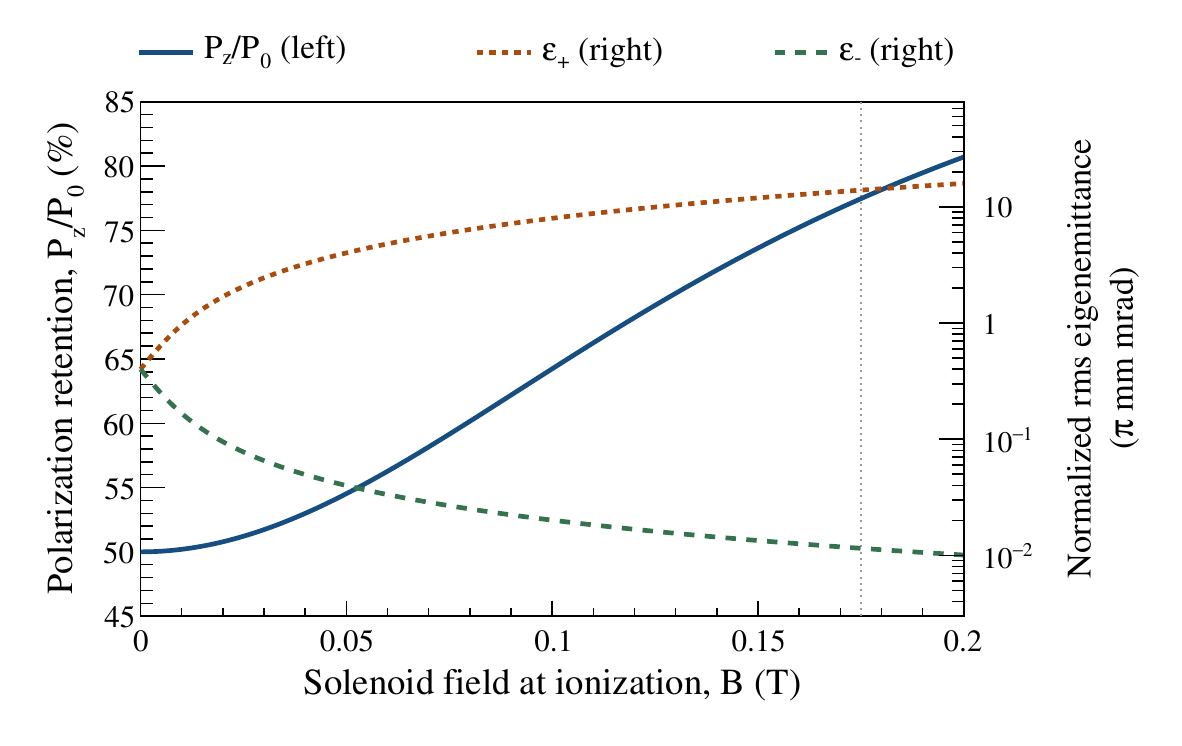}
\caption{Polarization retention at ionization (left axis) and normalized transverse rms eigenemittances of the round source (logarithmic right axis). The zero-field emittance is $0.4~\pi\,\mathrm{mm\,mrad}$ and the effective rms source size is 5.3~mm. The dotted vertical line marks the target operating field of 0.175~T.}
\label{fig:bscan}
\end{figure}

Figure~\ref{fig:bscan} shows how a longitudinal magnetic field preserves the muon polarization at ionization. When ground-state muonium forms with an unpolarized electron, the hyperfine interaction transfers polarization between the two spins~\cite{Ferrell1960}. A field parallel to the initial muon spin suppresses this transfer~\cite{Hughes1970Muonium}. Averaged over the hyperfine oscillation, the fraction of the initial polarization $P_0$ retained at ionization is
\[
  r(B_z)=\frac{P_z}{P_0}=1-\frac{1}{2[1+(B_z/B_{\rm hf})^2]},
  \qquad B_{\rm hf}\simeq0.1585~{\rm T}.
\]
At fixed muon count and analyzing power, doubling the spin-measurement figure of merit $NP_z^2$ relative to zero field requires $r=1/\sqrt{2}$, up from $r(0)=1/2$. The corresponding uniform-field threshold is 0.133~T. We choose a target operating field of 0.175~T, for which $r=0.775$. The polarization term alone then gives a gain of 2.4, leaving a margin for aperture losses and muon decay in pursuing a twofold gain at the beamline exit.

To choose the operating field, we also consider the transverse acceptance required to transport the beam. For a round source of intrinsic normalized rms emittance $\varepsilon_u$ and one-plane rms size $\sigma$, a uniform solenoid field $B$ at ionization gives two transverse eigenemittances [Eq.~(22) of Ref.~\cite{Kuriki2018}],
\[
 \varepsilon_\pm=\sqrt{\varepsilon_u^2+\mathcal{L}^2}\,\pm\mathcal{L},
 \qquad \mathcal{L}=\frac{e|B|\sigma^2}{2m_\mu c},
\]
where $\mathcal{L}$ is half the mean canonical angular momentum in units of $m_\mu c$~\cite{Piot2006}. For Figure~\ref{fig:bscan}, we use a normalized rms emittance of $0.4~\pi\,\mathrm{mm\,mrad}$ and an effective rms source size of 5.3~mm, both representative of J-PARC ultraslow-muon beam studies~\cite{Abe2019MuonG2EDM,Nakazawa2023UlineProfile}. Although the precise values depend on the incident muon beam profile and laser parameters, they provide order-of-magnitude benchmarks for this study. Throughout this paper, $\pi$ is included in the emittance unit by convention. At 0.175~T, the two eigenemittances are $0.012$ and $14~\pi\,\mathrm{mm\,mrad}$. The larger value is about 35 times the zero-field emittance. At an extraction energy of 30~keV, the larger eigenemittance corresponds to a geometric emittance of about $580~\pi\,\mathrm{mm\,mrad}$, comparable to the geometric emittance estimated for the upstream surface-muon beam before cooling~\cite{Aritome2025Acceleration}. To accommodate the beam where the betatron function or dispersion is large, the emittance-exchange line may therefore require larger clear bores than the upstream beamline. The choice of 0.175~T balances the polarization gain against this growing aperture requirement.

\begin{figure*}[t]
\centering
\includegraphics[width=\linewidth]{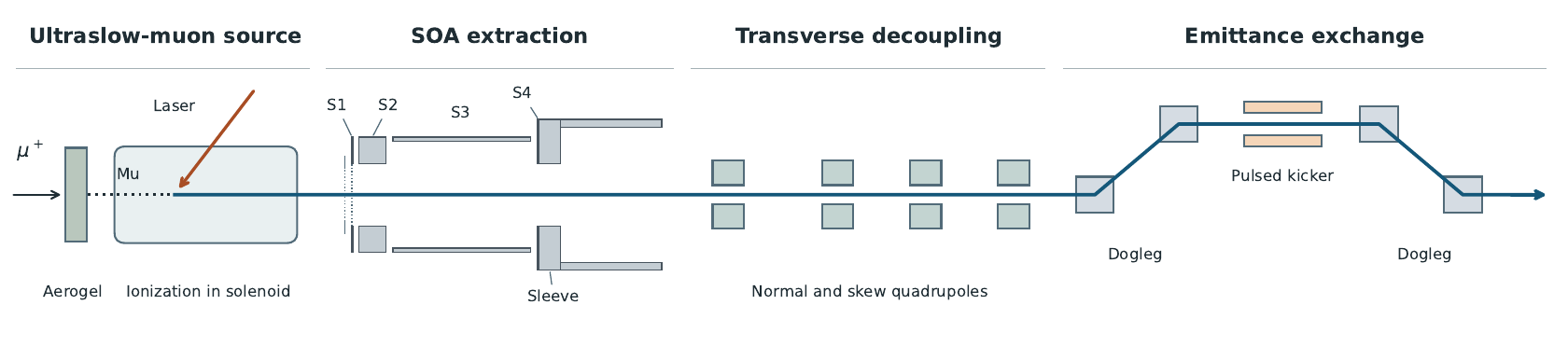}
\caption{Conceptual layout from muonium production to horizontal--longitudinal emittance exchange. The blue line follows the positive muons after laser ionization. The SOA cross section follows the electrode geometry in Fig.~\ref{fig:soa_envelope}.}
\label{fig:beamline}
\end{figure*}

Figure~\ref{fig:beamline} shows the conceptual layout of the beamline studied here. After laser ionization of muonium and electrostatic extraction of the resulting ultraslow muons, normal and skew quadrupoles decouple the horizontal and vertical motion, with the aim of placing the larger eigenemittance in the horizontal plane. In the exchange section, the first dogleg introduces horizontal dispersion, a time-dependent transverse kicker correlates horizontal momentum with arrival time, and the second dogleg completes the intended exchange between the horizontal and longitudinal phase planes~\cite{Emma2006Exchange,Ruan2011Exchange}.

\section{Detailed design}
\label{sec:detailed}
\newcommand{\Nsoa}{100{,}000}
\newcommand{\MeanK}{29.8}
\newcommand{\SigmaK}{22}
\newcommand{\SigmaT}{1.1}
\newcommand{\Pol}{0.775}
\newcommand{\SoaSize}{(36, 11)}
\newcommand{\SoaMom}{(33, 70)}
\newcommand{\SoaProj}{(11, 2.1)}
\newcommand{\SoaEigen}{(13, 0.0047)}
\newcommand{\SoaRhoA}{(81, 6.3)}
\newcommand{\SoaRhoB}{(0.96, 0.98)}
\newcommand{\SoaRhoC}{(0.77, 0.84)}
\newcommand{\SourceSize}{5.2}
\newcommand{\SoaX}{36}
\newcommand{\SoaY}{11}
\newcommand{\NBone}{99{,}948}
\newcommand{\BoneY}{1.4}
\newcommand{\BoneAngle}{9.5}
\newcommand{\BoneProj}{(16, 0.31)}
\newcommand{\BoneEigen}{(16, 0.12)}
\newcommand{\Ngate}{91{,}418}
\newcommand{\Teff}{81.3}
\newcommand{\Nout}{91{,}485}
\newcommand{\EinX}{13}
\newcommand{\EinY}{0.21}
\newcommand{\EinL}{0.059}
\newcommand{\EoutX}{0.81}
\newcommand{\EoutY}{0.23}
\newcommand{\EoutL}{13}

Sections~\ref{sec:source}--\ref{sec:exchange} describe the layout, design procedure, and simulation results for each stage of the beamline, from ultraslow-muon production and extraction through transverse decoupling to emittance exchange. Section~\ref{sec:performance} presents the end-to-end beam performance and discusses its implications for spin-dependent measurements and downstream acceleration.

\subsection{Ultraslow-muon source and extraction}
\label{sec:source}

For the final validation of the entire beamline, we tracked an independent sample of $10^5$ muons from ionization at 0.175~T using the optimized beamline settings. For the two incident muon bunches, we sample positions at the aerogel target from the J-PARC MLF H-line design profile ($\sigma_x=31~\mathrm{mm}$, $\sigma_y=14~\mathrm{mm}$)~\cite{Otani2018Extraction}. We assume uniform stopping depths over the first 7~mm and model muonium diffusion to the surface in a semi-infinite medium~\cite{Zhang2022Diffusion}, using $D=870~\mathrm{cm^2/s}$ from a separate laser-ablated aerogel sample~\cite{Marshall2016Diffusion}. We propagate the emitted atoms in vacuum with a 300~K thermal velocity distribution~\cite{Beare2020Emission} and weight ionization by the product of the Gaussian laser intensities at 122 and 355~nm. The assumed $D_{4\sigma}$ beam widths ($y\times z$) are $13.3\times5.6$~mm at 122~nm and $5.7\times1.9$~mm at 355~nm. We place both laser axes 3~mm from the surface, within the reported range of 2--4~mm~\cite{Kamioka2026Laser}. The resulting effective rms size at ionization, $\sqrt{\sigma_x\sigma_y}=\SourceSize$~mm, is consistent with the benchmark value of 5.3~mm used in Sec.~\ref{sec:concept}.

The SOA electrostatic lens extracts the muons at a nominal energy of 30~keV, as on the J-PARC MLF U-line~\cite{Nakazawa2023UlineProfile,Kanda2023Uline}, where ultraslow muons are used for depth-resolved $\mu$SR~\cite{Kanda2026Depth}. This is also the design injection energy of the radio-frequency quadrupole (RFQ) proposed specifically for muon acceleration at J-PARC~\cite{Kondo2015muRFQ}. We retain the axial electrode positions of the reference geometry for the J-PARC muon $g-2$ and electric dipole moment experiment~\cite{E34TDR,Otani2018Extraction} and increase the aperture radii by 15\% to accommodate the magnetized beam. We obtained the electric field from a finite-difference solution of Laplace's equation on an axisymmetric $(r,z)$ grid with fixed electrode potentials. With the target at 30.0~kV and S4 grounded, we adjusted the S1, S2, and S3 potentials together with the downstream optics (Sec.~\ref{sec:decouple}). The optimized S1, S2, and S3 potentials are 29.5, 2.5, and 1.5~kV, respectively. We take the S1 plane as $z=0$.

A Helmholtz pair provides the longitudinal field at ionization. The two coils have a radius and separation of 200~mm and are centered about the ionization plane at $z=-7$~mm. A third, oppositely driven coil of radius 323~mm is centered at $z=342$~mm. We modeled the three coils as thin circular current loops and calculated the magnetic field from the curl of their combined vector potential. To produce 0.175~T at the ionization center, we used approximately 40.6~kA-turns in each main coil and $-12.3$~kA-turns in the compensation coil. The maximum vector field deviation from $0.175~\mathrm{T}\,\hat{\mathbf z}$ was 0.60\% over the ionization region ($r\leq55$~mm, $|z+7~\mathrm{mm}|\leq2$~mm). The compensation coil reduced the residual coil field to at most 3.9~mT over $0.415\leq z\leq0.966$~m and $r\leq80$~mm, limiting beam rotation during transverse matching.

\begin{figure*}[t]
\centering
\includegraphics[width=.95\linewidth]{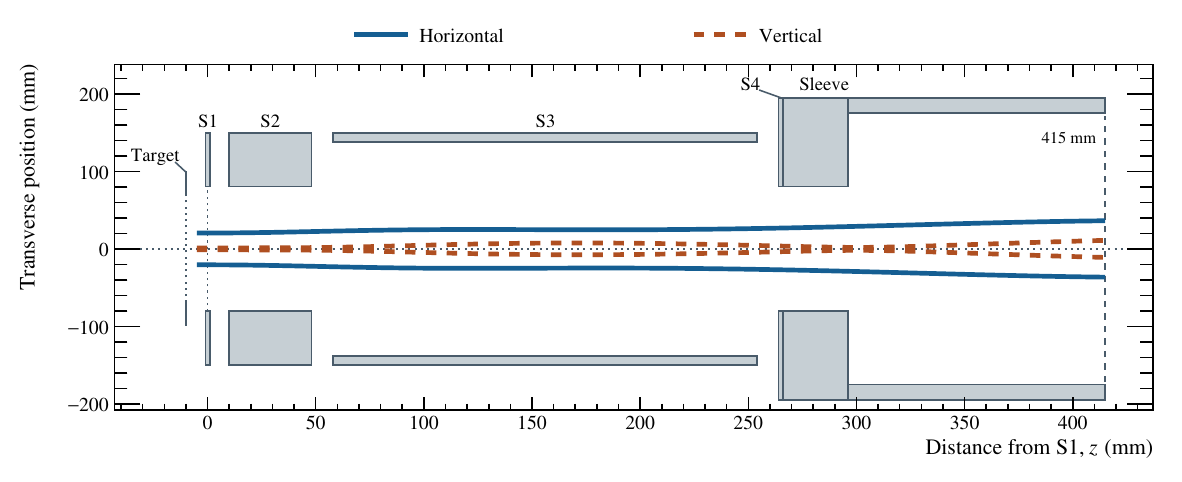}
\caption{SOA electrode cross section and GPT beam envelopes at a source field of 0.175~T. Each curve pair shows the centroid plus and minus one rms width of the particles reaching that plane. Shading indicates the electrode and pipe walls. The vertical line at $z=415$~mm marks the SOA exit.}
\label{fig:soa_envelope}
\end{figure*}

We tracked the validation sample with General Particle Tracer (GPT), version 3.21~\cite{GPTcode}, using the field maps described above and the quadrupole fringe fields described in Section~\ref{sec:decouple}. Space-charge effects were neglected in the tracking simulations. Figure~\ref{fig:soa_envelope} shows the horizontal and vertical beam envelopes during extraction at 0.175~T. All muons reached the SOA exit at $z=415$~mm, where the horizontal and vertical rms widths were $\SoaX$ and $\SoaY$~mm, respectively. Table~\ref{tab:soa_output} summarizes the beam parameters at this plane. Because the first quadrupole fringe field extends into the SOA, we included the vector potential when evaluating the transverse covariance matrix.

\begin{table}[t]
\centering
\caption{GPT beam parameters at the SOA output ($z=415$~mm) for a source field of 0.175~T. The transverse coordinates are $u=(x,q_x,y,q_y)$ with $q_i=P_i/p_0$, where $P_i$ denotes canonical momentum in the transverse radial gauge and $p_0$ corresponds to a kinetic energy of 30~keV. Correlations are $\rho_{ij}=\mathrm{cov}(u_i,u_j)/(\sigma_i\sigma_j)$. Polarization retention is evaluated at ionization using the local field and the hyperfine model.}
\label{tab:soa_output}
\small
\begin{tabular*}{\columnwidth}{@{\extracolsep{\fill}}lr@{}}
\hline
Parameter & 0.175~T \\
\hline
Mean kinetic energy (keV) & $\MeanK$ \\
Rms kinetic-energy spread (eV) & $\SigmaK$ \\
Rms arrival-time spread (ns) & $\SigmaT$ \\
Mean polarization retention $P_z/P_0$ & $\Pol$ \\
$(\sigma_x,\sigma_y)$ (mm) & $\SoaSize$ \\
$(\sigma_{q_x},\sigma_{q_y})$ ($10^{-3}$) & $\SoaMom$ \\
Projected $(\varepsilon_{n,x},\varepsilon_{n,y})$ ($\pi\,\mathrm{mm\,mrad}$) & $\SoaProj$ \\
Eigenemittances $(\varepsilon_{n,+},\varepsilon_{n,-})$ ($\pi\,\mathrm{mm\,mrad}$) & $\SoaEigen$ \\
\hline
$10^3(1-\rho_{12},1-\rho_{34})$ & $\SoaRhoA$ \\
$(\rho_{13},\rho_{14})$ & $\SoaRhoB$ \\
$(\rho_{23},\rho_{24})$ & $\SoaRhoC$ \\
\hline
\end{tabular*}
\end{table}

\subsection{Design of transverse decoupling}
\label{sec:decouple}

The transverse decoupling section suppresses correlations between the horizontal and vertical planes and places the larger transverse eigenemittance in the horizontal plane for exchange with the longitudinal emittance. For an input covariance matrix $\Sigma_\perp$ in the coordinates of Table~\ref{tab:soa_output}, the ideal transverse transfer matrix $M$ satisfies
\[
 \begin{gathered} M\Sigma_\perp M^{\mathrm T}=\mathrm{diag}(\Sigma_x,\Sigma_y),\\
 \sqrt{\det\Sigma_x}=\varepsilon_{+},\quad
 \sqrt{\det\Sigma_y}=\varepsilon_{-},\end{gathered}
\]
where $\varepsilon_{\pm}$ are the geometric rms eigenemittances at the input. In the momentum convention of Table~\ref{tab:soa_output}, the exchange optics of Sec.~\ref{sec:exchange} give reference Twiss parameters of $(\alpha_x,\beta_x)=(-1.83,1.86~\mathrm{m})$ and $(\alpha_y,\beta_y)=(-1.62,0.261~\mathrm{m})$ at the first dogleg entrance. These Twiss parameters and the unrounded input covariance matrix summarized in Table~\ref{tab:soa_output} fix the output covariance matrix but leave one phase advance per transverse mode free. We chose these phase advances so that $M_{12}=M_{34}=0$. For $x$ and $y$ in meters and dimensionless $q_x$ and $q_y$, the resulting ideal matrix is, to two significant figures,
{\small
\[
\setlength{\arraycolsep}{2.5pt}
 M\simeq\begin{pmatrix}
  0.75&0&-0.69&0.18\\
 -0.20&1.1&-2.8&0.50\\
 -0.26&0.13&0.53&0\\
  1.2&-1.2&-11&1.6
 \end{pmatrix}.
\]}

To realize this transfer matrix, we designed a beamline of four quadrupoles with independently adjustable normal and skew components. Each quadrupole has a bore radius of 100~mm and a pole length of 100~mm. The first magnet is centered at $z=465$~mm, and the successive center-to-center distances are 250, 200, and 200~mm. We calculated the three-dimensional magnetic field by solving Laplace's equation for the magnetic scalar potential with a finite-difference method. We imposed constant potentials of alternating sign on the surfaces of the finite-length hyperbolic poles. The integrated gradient divided by the central gradient gives an effective length of 207~mm. We rotated and scaled the map to obtain the specified normal and skew gradients. The three-dimensional field maps calculated independently for each quadrupole were superposed in the particle-tracking simulations. The tracking calculation includes overlapping fringe fields, the residual source-coil field, and steering at the fourth quadrupole, with equivalent horizontal and vertical deflection angles of $+15$ and $-0.53$~mrad, respectively.

With the exchange optics fixed, we varied the three SOA voltages and the normal and skew gradients of all four quadrupoles. We first tracked probe trajectories to the dogleg entrance and used finite differences to estimate their response to each setting. We used a bounded least-squares fit to generate candidate settings and refined the settings with the L-BFGS-B algorithm~\cite{Byrd1995LBFGSB}. We then tracked the source distribution through the three-dimensional fields and compared transmission and horizontal emittance downstream. Among settings with comparable transmission, we selected the one that gave a small vertical beam size and angular spread at the dogleg entrance. Table~\ref{tab:decoupling_settings} lists the resulting quadrupole gradients.

\begin{table}[b]
\caption{Optimized settings of the decoupling quadrupoles. The center position $z$ is measured from S1. The central normal and skew gradients $G_n$ and $G_s$ define the gradient magnitude $G$ and equivalent skew angle $\theta$ through $G_n=G\cos(2\theta)$ and $G_s=G\sin(2\theta)$, with $G\geq 0$.}
\label{tab:decoupling_settings}
\begin{ruledtabular}
\begin{tabular}{lrrrrr}
Magnet & $z$ & $G_n$ & $G_s$ & $G$ & $\theta$\\
 & (mm) & (T/m) & (T/m) & (T/m) & (deg)\\
\hline
Q1 & 465 & $+0.15$ & $+0.37$ & $0.40$ & $+34$ \\
Q2 & 715 & $-0.055$ & $-0.43$ & $0.44$ & $-49$ \\
Q3 & 915 & $+0.056$ & $+0.21$ & $0.22$ & $+37$ \\
Q4 & 1115 & $+0.26$ & $-0.066$ & $0.27$ & $-7.1$ \\
\end{tabular}
\end{ruledtabular}
\end{table}

\begin{figure*}[t]
\centering
\includegraphics[width=.93\linewidth]{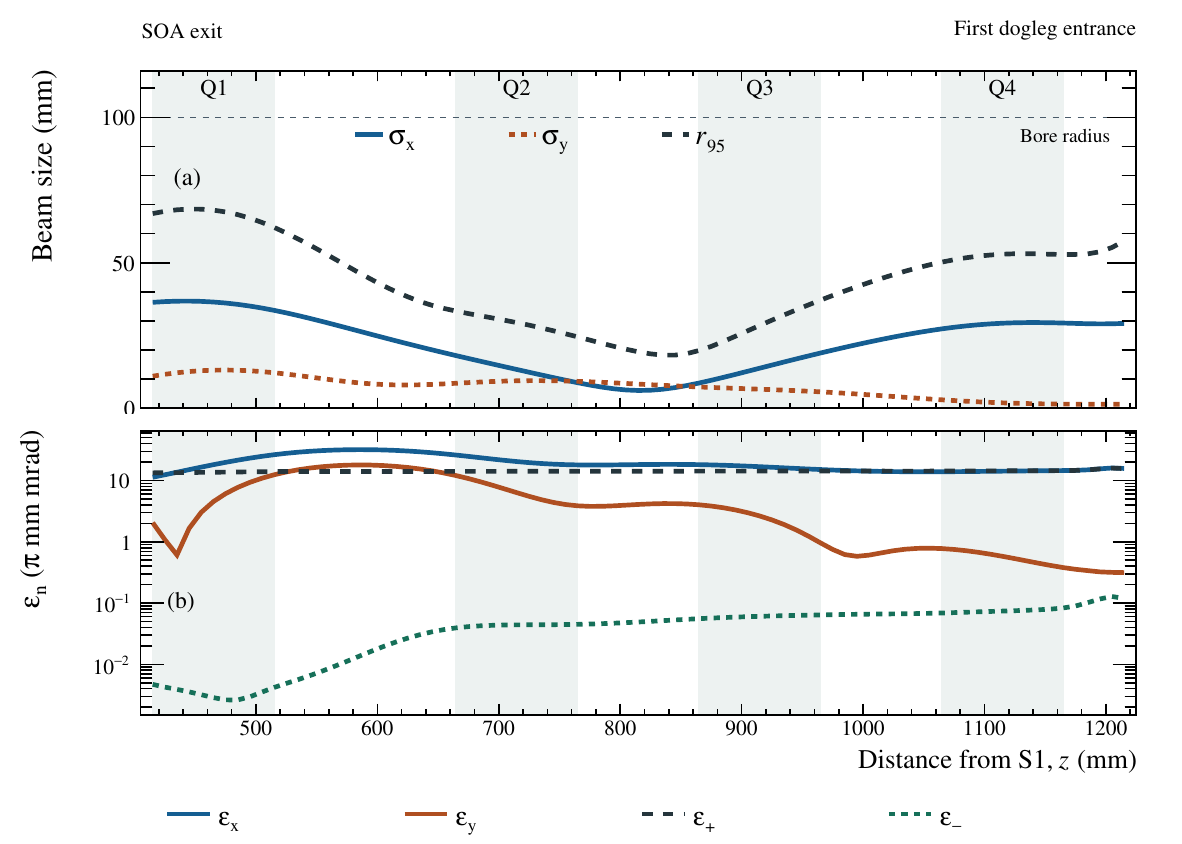}
\caption{GPT tracking from the SOA exit to the first dogleg. (a) Horizontal and vertical rms widths and radius $r_{95}$ containing 95\% of the particles at each plane. The dashed line indicates the bore radius. (b) Projected normalized rms emittances $\varepsilon_x$ and $\varepsilon_y$ and normalized rms eigenemittances $\varepsilon_+$ and $\varepsilon_-$, evaluated in the canonical coordinates of Table~\ref{tab:soa_output}. The shaded bands show the pole lengths.}
\label{fig:decoupling}
\end{figure*}

Figure~\ref{fig:decoupling} shows the rms beam sizes, projected emittances, and transverse eigenemittances. At the first quadrupole center, 95\% of the muons lay within a radius of 68~mm. At the first dogleg entrance, we used the canonical coordinates of Table~\ref{tab:soa_output} to obtain projected normalized rms emittances $(\varepsilon_{n,x},\varepsilon_{n,y})=\BoneProj$ and eigenemittances $(\varepsilon_{n,+},\varepsilon_{n,-})=\BoneEigen$, in units of $\pi\,\mathrm{mm\,mrad}$. The horizontal projection agreed with the larger eigenemittance to within 1\%. The vertical projection remained 2.6 times the smaller eigenemittance, indicating residual coupling. 
The smaller rms eigenemittance increased from 0.0047 to 0.12 $\pi$  mm mrad, indicating a departure from the ideal linear symplectic transport assumed in the design.

\subsection{Emittance exchange}
\label{sec:exchange}

The exchange section aims to reduce the horizontal emittance by exchanging it with the smaller longitudinal emittance. It consists of two dispersive doglegs separated by a pulsed electrostatic kicker. As in the RF-deflector scheme demonstrated with electrons~\cite{Ruan2011Exchange}, the transverse kick varies with arrival time. The choice of plate spacing offers some flexibility in accommodating the broad muon beam at 30~keV. In the coordinates $u_x=(x,p_x/p_0)$ and $u_z=(\zeta,\delta)$, where $\zeta=-\beta_0 c\,\Delta t$ and $\delta$ is the relative momentum deviation, the first-order transfer matrix is
\[
 \begin{pmatrix}u_x\\u_z\end{pmatrix}_{\rm out}
 =\begin{pmatrix}A&B\\C&D\end{pmatrix}
  \begin{pmatrix}u_x\\u_z\end{pmatrix}_{\rm in}.
\]
For ideal exchange, $A=D=0$. Symplecticity then requires $\det B=\det C=1$. The dogleg optics and kicker strength determine how $B$ maps the input longitudinal ellipse into the horizontal plane and $C$ maps the input horizontal ellipse into the longitudinal plane~\cite{Emma2006Exchange,Ruan2011Exchange}.

Each dogleg consists of two dipoles that bend the reference trajectory in opposite directions by 0.85~rad each. Each dipole has a full vertical gap of 40~mm and a nominal arc length of 65~mm along the reference trajectory. The straight sections between the dipoles are 460 and 360~mm long in the first and second doglegs, respectively. We placed three quadrupoles in the first straight section and two in the second, each with a bore radius of 45~mm and a pole length of 50~mm. We used the three-dimensional finite-difference method of Sec.~\ref{sec:decouple} to calculate the magnetic fields, with rectangular poles for the dipoles and hyperbolic poles for the quadrupoles. Pulsed kickers operated at PSI and ISIS guided the electrode design and the choice of drive parameters~\cite{Tishchenko2013MuLan,Hillier2019ISIS}. The kicker consists of two pairs of electrodes, each 45~mm long and 120~mm high, with a horizontal gap of 70~mm and a 10~mm separation between stages. The vertical aperture was limited to 100~mm in the tracking simulations. The differential voltage applied to each electrode pair was modeled as a triangular waveform with a period of 80~ns, represented by the first 20 odd Fourier harmonics with Gaussian smoothing of 0.95~ns rms. To shape the net kick as a function of arrival time, we delayed the downstream waveform by 13~ns. We calculated the three-dimensional electrostatic field with both electrode pairs present and superposed the two field maps using the individual drive waveforms.

\begin{figure*}[t]
\centering
\includegraphics[width=.88\linewidth]{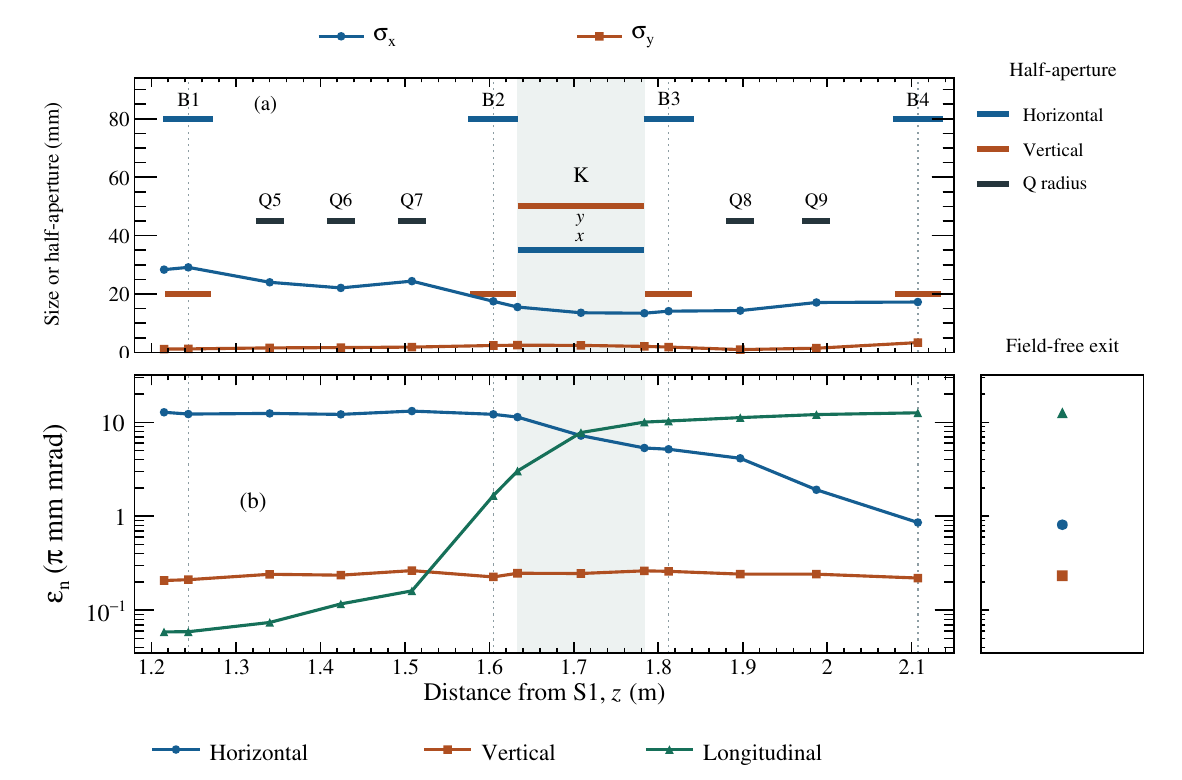}
\caption{GPT tracking through the exchange section. (a) The curves show the rms beam sizes in laboratory coordinates $x$ and $y$ at fixed $z$. \rev{The bars indicate local half-apertures. At B1--B4, the horizontal and vertical half-apertures are 80 and 20~mm, respectively. The quadrupole bore radius is 45~mm. The kicker half-apertures are 35~mm horizontally and 50~mm vertically.} (b) Projected normalized rms emittances in the horizontal, vertical, and longitudinal planes. Each marker represents the same $\Nout$ muons that reached the field-free observation plane, with no time selection or decay weighting. Coordinates follow Table~\ref{tab:exchange} at fixed laboratory $z$. The curves extend to the center of B4. Dotted lines mark the dipole centers, and shading indicates the kicker region (K). The lower-right panel shows the emittances at the field-free observation plane downstream of B4, outside the plotted $z$ scale.}
\label{fig:exchange}
\end{figure*}

We determined the initial kicker strength $k$, the horizontal kick per unit $\zeta$, from the horizontal dispersion $\eta_0$ of the layout without quadrupoles using the thin-kicker exchange condition $\eta_0 k=-1$. Adding quadrupoles to reduce aperture losses also changed the dispersion at the kicker. Starting from the transfer-matrix solution, we used differential evolution~\cite{Storn1997DE} followed by sequential least squares programming (SLSQP)~\cite{Kraft1988SQP} to search for quadrupole gradients, kicker amplitudes, and timing that reduced the horizontal emittance while maintaining high transmission. We evaluated candidate settings by tracking particles through the three-dimensional fields. At 0.175~T, we kept the exchange optics fixed and rematched the upstream section as described in Sec.~\ref{sec:decouple}. Table~\ref{tab:exq} lists the dipole, quadrupole, and kicker settings.

\begin{figure*}[t]
\centering
\includegraphics[width=.99\linewidth]{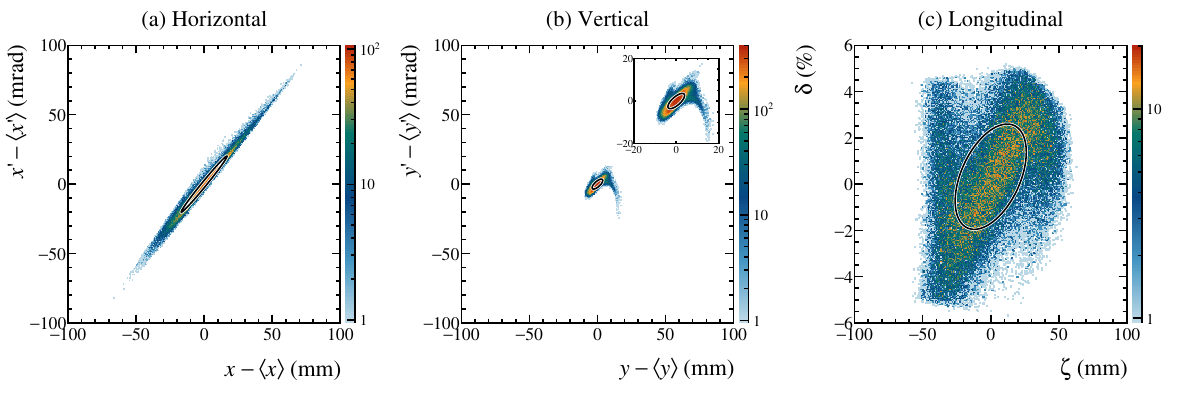}
\caption{\rev{Phase-space distributions of the $\Nout$ muons at $z=2.200$~m, 64~mm beyond the nominal exit of B4, including the residual fringe field. Colors give counts per bin on a logarithmic scale. The $1\sigma$ ellipses use the covariance matrices of all particles, without time or decay weighting. In (a) and (b), positions and slopes ($x'=p_x/p_z$, $y'=p_y/p_z$) are plotted relative to their means. The inset magnifies the vertical distribution. In (c), the longitudinal phase-space coordinates are $\zeta=-\beta_0 c(t-\langle t\rangle)$ and $\delta=(p-p_0)/p_0$, where $\beta_0$ and $p_0$ correspond to a 30~keV reference muon.}}
\label{fig:exit_phase}
\end{figure*}

\begin{table}[tb]
\caption{Element positions and settings in the emittance exchange section. The distance $s$ follows the reference trajectory from S1 to the center of each element. $B_y$ is the vertical field at the center of each dipole. The quadrupole columns give the central and integrated normal gradients. For each kicker stage, $V_{\rm pk}$ is the peak differential voltage and $|\dot V|_{\max}$ is the maximum absolute voltage slew rate.}
\label{tab:exq}
\begin{ruledtabular}
\setlength{\tabcolsep}{3pt}
\begin{tabular}{lrrrrrr}
Element & $s$ & $B_y$ & $G_n$ & $\int G_n\,d\ell$ & $V_{\rm pk}$ & $|\dot V|_{\max}$\\
& (mm) & (mT) & (T/m) & (mT) & (kV) & (V/ns)\\
\hline
B1 & 1247.5 & $+63$ & --- & --- & --- & --- \\
Q5 & 1382.5 & --- & $-0.31$ & $-30$ & --- & --- \\
Q6 & 1510.0 & --- & $-0.19$ & $-19$ & --- & --- \\
Q7 & 1637.5 & --- & $+0.29$ & $+28$ & --- & --- \\
B2 & 1772.5 & $-68$ & --- & --- & --- & --- \\
K1 & 1852.5 & --- & --- & --- & 7.1 & 370 \\
K2 & 1907.5 & --- & --- & --- & 6.0 & 310 \\
B3 & 1987.5 & $+67$ & --- & --- & --- & --- \\
Q8 & 2105.0 & --- & $-0.38$ & $-36$ & --- & --- \\
Q9 & 2241.6 & --- & $+0.059$ & $+5.7$ & --- & --- \\
B4 & 2412.5 & $-60$ & --- & --- & --- & --- \\
\end{tabular}
\end{ruledtabular}
\end{table}

Figure~\ref{fig:exchange} shows the GPT results for $10^5$ muons at the optimized settings. The exchange section transmitted 91.5\% of the incident muons, excluding decay loss. The kicker region accounted for 59\% of the losses. Shorter electrodes with a wider gap could reduce these losses if they delivered the same kick. For the transmitted muons, the longitudinal emittance at the exit was $12.7~\pi\,\mathrm{mm\,mrad}$, within 2\% of the horizontal emittance of $12.8~\pi\,\mathrm{mm\,mrad}$ evaluated for the same subset at the first dogleg entrance. The latter value differs from the $16~\pi\,\mathrm{mm\,mrad}$ reported in Sec.~\ref{sec:decouple}, which was evaluated for all muons reaching the entrance using canonical momenta. The final horizontal emittance was $\EoutX~\pi\,\mathrm{mm\,mrad}$, about 14 times the ideal value of $\EinL~\pi\,\mathrm{mm\,mrad}$. A linear least-squares fit to the transmitted particles, $u_{x,\mathrm{out}}\simeq\hat A u_{x,\mathrm{in}}+\hat B u_{z,\mathrm{in}}$, yielded a horizontal emittance of $0.65~\pi\,\mathrm{mm\,mrad}$, which fell to $0.075~\pi\,\mathrm{mm\,mrad}$ when we omitted the fitted $\hat A$ term. This residual dependence on the incident horizontal coordinates limited the exchange at high transmission within the available apertures.

\subsection{End-to-end beam performance}
\label{sec:performance}

\rev{With the 40~ns kicker window, 91.4\% of the muons at $z=0.600$~m reached the downstream edge of B4. Including muon decay (89.0\% survival) reduced the transmission to 81.3\%. GPT-Spin~\cite{GPTcode,GPTSpin2021} solved the Thomas--BMT equation for a subsample of $10^4$ muons using an adaptive fifth-order Runge--Kutta method. For the accepted muons, the mean longitudinal polarization decreased by less than 1\%, from $0.775P_0$ at ionization (Sec.~\ref{sec:concept}) to $0.769P_0$ at the beamline exit. The statistical figure of merit $NP_z^2$ thus nearly doubled (a factor of 1.92) relative to the same incident count with zero-field polarization $P_0/2$.}

\rev{Figure~\ref{fig:exit_phase} shows the beam at $z=2.200$~m, where the horizontal distribution is more compact than at the field-free observation plane. Table~\ref{tab:exchange} compares the zero-field reference with the optimized beamline. The projected horizontal rms emittance rose from $11~\pi\,\mathrm{mm\,mrad}$ at the SOA exit to $32~\pi\,\mathrm{mm\,mrad}$ at $z=0.555$~m. The values near Q1 illustrate the large projected transverse emittances before decoupling. At the beamline exit, the horizontal, vertical, and longitudinal emittances were 0.81, 0.23, and $13~\pi\,\mathrm{mm\,mrad}$, respectively.} The final horizontal emittance was 2.4 times the zero-field SOA reference value. At the same momentum and horizontal beta function, this corresponds to a factor of 1.6 in rms beam size. A downstream channel with this margin in horizontal aperture could accommodate the same number of rms widths. Although the vertical emittance increased by a factor of 12 relative to the zero-field reference, it remained smaller than the horizontal emittance of the reference beam.

\begin{table*}[t]
\caption{\rev{Beam parameters at the indicated planes. Projected normalized rms emittances are in $\pi\,\mathrm{mm\,mrad}$. The zero-field reference uses the same source sample and SOA geometry, with T, S1, S2, and S3 at 30.0, 29.6, 25.0, and 22.8~kV, respectively. The planes at 0.555 and 1.215~m are near Q1 and at the first dogleg entrance, respectively. All particles reaching each plane are included without time cuts or decay weights. We use mechanical momenta and longitudinal coordinates $c\Delta t$ and $\Delta K/(m_\mu c^2)$. At the SOA exit, the projected emittances calculated using mechanical and canonical momenta agree to the precision shown. The increase near Q1 is observed with both definitions. All ratios quoted in the text are calculated using unrounded values.}}
\label{tab:exchange}
\ifshowchanges\color{revision}\fi
\begin{ruledtabular}
\setlength{\tabcolsep}{6pt}
\begin{tabular}{lrrrrr}
& Reference & \multicolumn{4}{c}{Optimized beamline}\\
\cline{2-2}\cline{3-6}
Parameter & SOA exit & SOA exit & Near Q1 & Dogleg entrance & Exit \\
\hline
$B_{\rm src}$ (T) & 0 & 0.175 & 0.175 & 0.175 & 0.175 \\
$z$ (m) & 0.415 & 0.415 & 0.555 & 1.215 & 2.900 \\
$\varepsilon_{n,x}$ & 0.33 & 11 & 32 & 16 & 0.81 \\
$\varepsilon_{n,y}$ & 0.020 & 2.1 & 16 & 0.30 & 0.23 \\
$\varepsilon_{n,L}$ & 0.067 & 0.058 & 0.056 & 0.060 & 13 \\
$\sigma_t$ (ns) & 1.0 & 1.1 & 1.0 & 1.1 & 5.1 \\
$\sigma_K$ (keV) & 0.024 & 0.022 & 0.022 & 0.022 & 1.4 \\
\end{tabular}
\end{ruledtabular}
\end{table*}

The longitudinal rms emittance increased by a factor of about 220, and the rms energy spread rose from 22~eV at the SOA exit to 1.4~keV after exchange. For $\mu$SR, the effect on the stopping profile depends on the sample. For example, if the mean implantation depth varies locally in proportion to the kinetic energy and the intrinsic rms range straggling is 20\% of that depth, adding the 4.5\% rms energy spread in quadrature broadens the profile by only 2.5\%. To estimate how much the energy spread could be reduced, we propagated the exit distribution through a 3~m drift followed by an ideal thin RF gap at 5~MHz. A sinusoidal voltage with a peak amplitude of 3.3~kV and a zero crossing at the mean arrival time reduced the rms energy spread by a factor of four to 0.34~keV. 
\rev{The proposed 30~keV muon RFQ~\cite{Kondo2015muRFQ} could provide further acceleration if the beam is matched to its transverse and longitudinal acceptances.}

\section{Conclusions}
\label{sec:summary}
We investigated the application of transverse decoupling and emittance exchange to the production of highly polarized ultraslow muons. A longitudinal magnetic field of 0.175~T increased the retained muon polarization from $0.500P_0$ to $0.775P_0$. The 30~keV beamline achieved an effective transmission of 81.3\% while suppressing transverse coupling and exchanging the horizontal and longitudinal emittances. These results indicate that a gain of approximately 2.0 in the statistical figure of merit $NP_z^2$ can be achieved even after accounting for beam losses and muon decay.

For the transmitted muons, the normalized horizontal rms emittance decreased from 32 to $0.81~\pi\,\mathrm{mm\,mrad}$ through the exchange section. The final longitudinal emittance agreed with the incident horizontal emittance to within 2\%. However, the final horizontal emittance remained 14 times the incident longitudinal emittance, indicating that the exchange was incomplete. Further improvement requires reducing the dependence of the outgoing horizontal coordinates on the incident horizontal coordinates while maintaining high transmission through the limited kicker aperture.

\begin{acknowledgments}
The author thanks Y. Yoshio for checking the first-order transfer-matrix calculations for the transverse decoupling section.
This work was supported by JSPS KAKENHI Grant Numbers JP25H01295 and JP25K24694 (formerly JP25H00401) and by the JST FOREST Program under Grant No.~JPMJFR212O.
\end{acknowledgments}

\section*{Data availability}
The data that support the findings of this article are not publicly available. The data are available from the author upon reasonable request.

\section*{AI Use Disclosure}
OpenAI ChatGPT and Codex were used to assist with the development of simulation and analysis codes, figure preparation, and manuscript preparation. The author directed their use, verified the numerical results, figures, and scientific content, and takes full responsibility for the manuscript.

\bibliography{references}
\end{document}